\documentclass[journal,10pt]{IEEEtran}
\usepackage{amsmath,amssymb,amsthm,graphicx,placeins,booktabs,multirow,cite}
\newtheorem{proposition}{Proposition}
\newtheorem{lemma}{Lemma}

\theoremstyle{definition}
\newtheorem{designrule}{Design Rule}
\begin{document}
\title{Regional Secrecy of Coherent Multi-Satellite LEO Downlinks With Artificial Noise}
\author{Haofan Dong,~\IEEEmembership{Graduate Student Member,~IEEE,} Xiaofang Wen, Houtianfu Wang,~\IEEEmembership{Student Member,~IEEE,} Hanlin Cai,~\IEEEmembership{Student Member,~IEEE,} and Dianxin Luan%
\thanks{Haofan Dong, Xiaofang Wen, Houtianfu Wang and Hanlin Cai are with the Department of Engineering, University of Cambridge, 9 JJ Thomson Avenue, Cambridge, CB3 0FA, United Kingdom (e-mail: hd489@cam.ac.uk; xw436@cam.ac.uk; hw680@cam.ac.uk; hc663@cam.ac.uk). Corresponding author: Haofan Dong.}%
\thanks{Dianxin Luan is with the Institute for Imaging, Data and Communications, School of Engineering, University of Edinburgh, Edinburgh, U.K. (e-mail: d.luan3017@gmail.com).}}
\maketitle

\begin{abstract}
We propose coherent joint transmission with artificial noise for a compact cluster of low-Earth-orbit satellites that serves a ground user under a common power-flux-density limit.
Under the same limit, total power and artificial-noise capability, this scheme raises the 10th-percentile regional secrecy rate above the better of a single-satellite and an independent-stream architecture in 136 of 144 configurations.
Both multi-satellite architectures place artificial noise in the $G-1$ between-satellite directions orthogonal to the user; without artificial noise, coherent transmission stays below the advantage threshold in every configuration.
For an eavesdropper with $m$ antennas and aperture $D$, we prove a rank condition and a small-aperture leakage law, giving a two-regime design rule.
When $m<G$, the between-satellite noise fills every eavesdropper dimension and the advantage holds in 99--100\% of the configurations.
When $m\ge G$, for three or four satellites, up to 16 eavesdropper antennas and up to 18~dB more eavesdropper signal-to-noise ratio, the advantage holds in most configurations while $D$ stays below a tenth of the adjacent-satellite fringe spacing, or about a quarter up to 6~dB.
An out-of-sample test with three eavesdropper antennas confirms this split.
The advantage holds in 113 of 136 configurations at a synchronization time loss of 8\%, and in 134 and 103 of 136 at phase errors of $8.46^\circ$ and $31^\circ$, the same timing error at 5.4 and 20~GHz.
At 1000~km altitude, the tenth-spacing limit ranges from 45~m for a compact S-band cluster to 9~cm for a wide Ka-band cluster.
\end{abstract}

\section{Introduction}
\IEEEPARstart{L}{ow}-Earth-orbit (LEO) satellites now serve ground terminals directly, and several satellites can combine their signals coherently to form a larger virtual aperture~\cite{tuzi2023swarm,tuzi2023distributed,duncan2023wideband,richter2020cooperative}. Recent work has shown how such clusters acquire channel state, compensate phase and precode jointly~\cite{zhu2026multisat,wang2026statistical,tamiru2026robust}. The same downlink also reaches every receiver inside its footprint. A passive eavesdropper on the ground can therefore listen without being detected, and satellite physical-layer security has become an active topic~\cite{li2020space,zheng2012multibeam,lei2011satellite,vazquez2019finite,jiang2022robust}.

Two physical constraints shape this problem. First, the radiation that a space station may place on the ground is limited by power-flux-density (PFD) limits in Article~21 of the ITU Radio Regulations, and by aggregate limits for non-geostationary systems in Article~22~\cite{itu2024rr}. A coherent cluster concentrates power at its focus, so it reaches the PFD limit at a lower transmit power than independent streams do. Second, the eavesdropper may carry several antennas. Artificial noise (AN) protects a link by filling the directions orthogonal to the user~\cite{goel2008artificial}, but an eavesdropper with enough antennas can separate signal from AN~\cite{khisti2010mimome}. Multi-satellite secrecy has been studied with joint optimization and learning~\cite{zhang2026securesatellite,zhang2026gnn,chan2024energy}, and receiver-centred protected zones have been studied for near-field arrays~\cite{liu2026protectedzone}. These works leave open whether coherent multi-satellite transmission improves regional secrecy over a single satellite and over independent streams when all three share the same PFD limit, power budget and AN capability, and how the answer changes with the eavesdropper's antenna count and aperture.

We answer this question for a compact cluster of $G=2$--$4$ satellites at about 1000~km altitude. The key observation is simple. When the satellites send one common data stream, the data occupy one direction in the $G$-dimensional space spanned by the satellites' beams toward the user. The remaining $G-1$ directions of that space are orthogonal to the user and can carry AN. We call this AN the between-satellite AN. Removing it requires an eavesdropper with at least $G$ antennas and an aperture that resolves the satellites. The resolution scale is the adjacent-satellite fringe spacing $\Lambda_{\mathrm{adj}}=\lambda R/b_{\mathrm{adj}}$, where $\lambda$ is the wavelength, $R$ the slant range and $b_{\mathrm{adj}}$ the spacing of neighbouring satellites.

The contributions are as follows.
\begin{enumerate}
\item We compare three LEO architectures under one aggregate PFD limit, one total power and one AN capability: a single satellite, $G$ satellites with independent streams, and $G$ satellites with a coherent common stream, all with AN. The metric is the 10th percentile of the secrecy rate over the region around the user, outside the focal disc of radius 60~m to 60~km. Coherent transmission with AN has an advantage (paired 95\% lower bound of at least 0.15~bit/s/Hz) in 136 of 144 configurations, and in 22 to 24 of 24 geometries when the reference schemes are re-optimized.
\item We map the eavesdropper array to the aperture ratio $x=D/\Lambda_{\mathrm{adj}}$, prove a rank condition for $m<G$ and a small-aperture leakage law for $m\ge G$, and combine them with the evaluated grid into a design rule. The advantage holds for $m<G$; for $G\in\{3,4\}$ and eavesdroppers with up to 16 antennas and up to 18~dB more SNR than the user, it holds in most configurations while $D\le\Lambda_{\mathrm{adj}}/10$, or $D\lesssim\Lambda_{\mathrm{adj}}/4$ when the SNR offset is at most 6~dB. An out-of-sample test at $m=3$ confirms the split.
\item We quantify two synchronization costs. A time loss of 8\% keeps the advantage in 113 of 136 configurations, against a published reference-signal overhead of 0.36--1.43\%~\cite{zhu2026multisat}, and phase errors up to the $8.46^\circ$ measured for GNSS-based phase synchronization of SAR satellites~\cite{rodriguessilva2025gnssphase} keep it in 134 of 136 for a single-antenna eavesdropper; a closed-form expression gives the resulting AN leakage at the user.
\item At 1000~km altitude, the aperture limit $\Lambda_{\mathrm{adj}}/10$ ranges from about 45~m (2~GHz, compact cluster) to about 9~cm (20~GHz, wide cluster).
\end{enumerate}

Section~\ref{sec:related} reviews related work. Section~\ref{sec:model} gives the system and threat models. Section~\ref{sec:analysis} derives the two eavesdropper regimes and the phase-leakage expression. Section~\ref{sec:results} presents the numerical results, and Section~\ref{sec:discussion} discusses design implications and limitations.

\section{Related Work}
\label{sec:related}

\subsection{Secrecy Rate, Artificial Noise and Multi-Antenna Eavesdroppers}
The secrecy rate of a wiretap channel is the difference between what the user and the eavesdropper can decode~\cite{wyner1975wiretap,csiszar1978broadcast}. Goel and Negi sent AN in the null space of the user's channel and showed that the protection depends on the eavesdropper's antenna count relative to the transmit dimensions~\cite{goel2008artificial}, and Khisti and Wornell characterized the secrecy capacity of the multi-antenna wiretap channel~\cite{khisti2010mimome}. Later work derived achievable rates and power splits for AN over fading channels~\cite{zhou2010artificial}, reviewed multi-user designs~\cite{mukherjee2014survey}, showed that a secrecy guard zone reduces the throughput cost of secrecy in decentralized networks~\cite{zhou2011throughput}, designed wideband hybrid beamforming with null-space AN~\cite{mao2025tensoran}, and showed that counting hardware power can change the preferred secure architecture~\cite{fotock2026secrecyenergy}. Our work uses the same AN principle; its new element is the count of AN directions that a distributed common stream creates and the aperture an eavesdropper needs to remove them.

\subsection{Satellite and LEO Physical-Layer Security}
Li \emph{et al.} surveyed physical-layer security in space information networks~\cite{li2020space}, and Dong and Akan bounded the identifiability of satellite RF fingerprints for physical-layer authentication~\cite{dong2026satprint}. Secure satellite transmission has been studied through multibeam beamforming~\cite{zheng2012multibeam}, power allocation under individual secrecy constraints~\cite{lei2011satellite}, finite-blocklength analysis of RF satellite channels~\cite{vazquez2019finite}, robust transmission under phase and angle uncertainty for GEO and LEO satellites~\cite{jiang2022robust}, and AN-aided Alamouti transmission from two LEO satellites~\cite{chan2024energy}. Other work added aerial reconfigurable surfaces to satellite--terrestrial links~\cite{yang2025satelliteris} and studied multi-satellite collaboration with integrated sensing~\cite{zhang2026securesatellite} and learned secrecy-rate optimization~\cite{zhang2026gnn}. Most of these studies optimize secrecy for given user channels and a known or statistically described eavesdropper channel. We compare architectures under a common PFD limit and evaluate the lower tail of the secrecy rate over a region of unknown eavesdropper positions.

\subsection{Coherent Multi-Satellite Transmission and Synchronization}
Satellite swarms can act as sparse antenna arrays for direct-to-device links~\cite{tuzi2023swarm,tuzi2023distributed}; related work studied cooperative MIMO across LEO satellites~\cite{richter2020cooperative} and wideband distributed beamforming for swarms~\cite{duncan2023wideband}. Phase synchronization sets the coherent gain~\cite{mudumbai2009distributed}. Tamiru \emph{et al.} derived the gain distribution under imperfect phase synchronization and robust precoding for swarms~\cite{tamiru2024statistical,tamiru2026robust}, Wang \emph{et al.} designed statistical-CSI precoding for OFDM multi-satellite systems~\cite{wang2026statistical}, and Zhu \emph{et al.} proposed joint CSI acquisition, feedback and phase synchronization whose reference signals occupy 0.36--1.43\% of the time--frequency resources~\cite{zhu2026multisat}. Lee \emph{et al.} analysed timing-aware satellite association under PFD normalization~\cite{lee2026timing}. These results set the synchronization costs that we charge to the coherent scheme.

\subsection{Distributed and Cell-Free Secure Transmission}
Distributed transmitters can place nulls and noise jointly, through distributed zero-forcing nulls with receiver feedback~\cite{brown2012nullforming} and nulls and sectorized jamming by groups of transmitters~\cite{kong2021multigroup}, and uncoordinated local jamming has been compared with jamming designed from global channel information~\cite{luo2013uncoordinated}. Zhu \emph{et al.} built AN in per-group null spaces to limit phase-noise leakage in massive MIMO~\cite{zhu2017hardware}, close to the leakage mechanism of Section~\ref{sec:phase}. Cell-free massive MIMO adds local partial zero-forcing~\cite{interdonato2020local} and designs against active eavesdropping~\cite{hoang2018cellfree,atiya2024cellfree}. As in our system, the AN space depends on how the transmitters are grouped; the satellite case adds a large slant range, so the eavesdropper's ability to resolve the transmitters depends on its aperture relative to $\lambda R/b_{\mathrm{adj}}$.

\subsection{Protected Zones, Beam Focusing and Radiation Limits}
Liu \emph{et al.} maximized the worst-case secrecy rate outside a receiver-centred protected zone for near-field arrays~\cite{liu2026protectedzone}, near-field beam focusing improves secrecy~\cite{droulias2024nearfield}, and frequency-diverse arrays deliver data only to a target location~\cite{molineaux2024spatial}. On the radiation side, LEO beamforming has been designed under aggregate interference limits toward protected receivers~\cite{jalali2024downlink,zheng2025cooperative}. We combine these two lines: a distributed satellite aperture focuses at the user, the PFD limit caps the radiated field, and the secrecy metric is evaluated over the region around the focus.

\section{System and Threat Model}
\label{sec:model}
\begin{figure*}[t]
\centering\includegraphics[width=.9\textwidth]{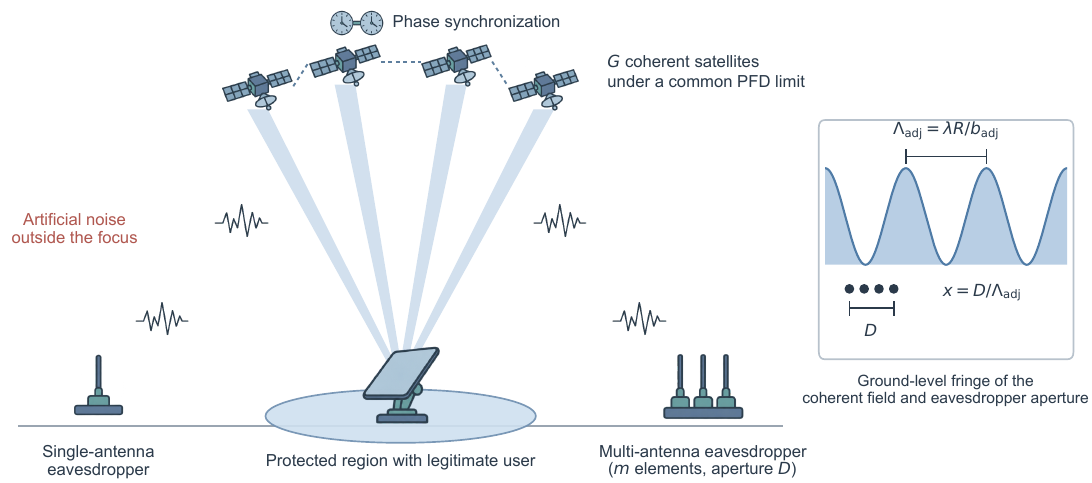}
\caption{System and threat model. A compact cluster of $G$ LEO satellites sends confidential data to a legitimate user in a protected region under a common PFD limit, and fills the directions orthogonal to the user with artificial noise. The eavesdropper is passive and may have one antenna or a uniform linear array of $m$ elements with aperture $D$. The inset shows the ground-level fringe of the coherent field: neighbouring satellites with spacing $b_{\mathrm{adj}}$ at range $R$ produce fringes with period $\Lambda_{\mathrm{adj}}=\lambda R/b_{\mathrm{adj}}$, and the eavesdropper aperture is measured by $x=D/\Lambda_{\mathrm{adj}}$.}
\label{fig:scene}
\end{figure*}

\subsection{Satellite Cluster and PFD Limit}
Fig.~\ref{fig:scene} shows the scenario. A cluster of $G\in\{2,3,4\}$ LEO satellites at altitude $h\approx1000$~km serves one ground user. The cluster diameter $\delta_{\mathrm c}$, the largest distance between two satellites, is $0.001h$, $0.01h$ or $0.05h$, that is 1, 10 or 50~km. The satellites form an arc on the orbital shell ($G=2,3,4$) or a regular polygon in a horizontal plane ($G=3,4$); together with three diameters this gives 15 geometries. Nine further geometries use random planar layouts, some compressed to be nearly collinear, at diameter $0.01h$. The user lies below the cluster centre on a spherical Earth. All lengths in the model scale with $h$, so the results depend only on the ratios in Table~\ref{tab:params}.

The cluster has $N=192$ transmit antennas in total, split equally into planar arrays of $L=N/G$ antennas per satellite ($8\times12$, $8\times8$ and $6\times8$ for $G=2,3,4$). The single-satellite reference uses one $12\times16$ array with the same $N$ at the cluster centre. The carrier is $f_c=2$~GHz (S band) or $20$~GHz (Ka band), and the signal bandwidth is $B\in\{5,20,100\}$~MHz.

All channels are line-of-sight with free-space amplitude decay $1/r$. Each array has half-wavelength element spacing at $f_c$, faces the user, and steers its data beam $\mathbf u_g$ to the user with phase shifts set at $f_c$; its array factor at a ground point is the product of two Dirichlet kernels of the direction-cosine offset, scaled by $f/f_c$. Each satellite compensates its own delay to the user, so all components arrive in phase at the user at every frequency, and at another point satellite $g$ contributes the phase $-2\pi f\Delta r_g/c$, where $\Delta r_g$ is the path-length difference relative to the user. Each array carries the share $L/N$ of the total power, so that, with lengths normalized by $h$, the squared channel norm from satellite $g$ is $(L/N)/r_g^2$ at every point. Its nominal channel gain to the user after phase alignment is the real positive scalar $b_g=\sqrt{L/N}/R_g$, with $R_g$ the slant range, and $\mathbf b=[b_0,\ldots,b_{G-1}]^T$. For a ground point $z$ and frequency $f$, let $\mathbf h_g(z,f)$ be the channel from satellite $g$. Its response along the data beam and its average response per within-satellite null mode are
\begin{equation}
a_g=\mathbf h_g^H\mathbf u_g,\qquad
q_g=\frac{\|\mathbf h_g\|^2-|a_g|^2}{L-1}.
\label{eq:responses}
\end{equation}
so the $L-1$ null modes share the array energy outside the data beam equally. The single satellite has the same responses with $L=N$, denoted $a_S$ and $q_S$, and the gain $b_S=1$ to the user at zenith.

All architectures obey one PFD limit at the ground. Article~21 of the Radio Regulations sets PFD limits per space station in reference bandwidths of 4~kHz or 1~MHz, with a dependence on elevation~\cite{itu2024rr}; we apply a limit of the same form conservatively to the aggregate field of the cluster, in normalized form. The limit is a symbol-averaged power spectral density limit $q_{\mathrm{ref}}$ per reference bandwidth $B_0=20$~MHz, so the admissible peak PFD integrated over the signal band is $q_{\mathrm{band}}=q_{\mathrm{ref}}B/B_0$. Let $P_{\mathrm D}$ and $P_{\mathrm{AN}}$ be the data and AN powers, normalized so that $P_{\mathrm D}+P_{\mathrm{AN}}\le1$, and let $w=B/B_0\in\{0.25,1,5\}$. The PFD constraint is
\begin{equation}
w^{-1}\left(c_{\mathrm D}P_{\mathrm D}+c_{\mathrm{AN}}P_{\mathrm{AN}}\right)\le q_{\mathrm{ref}},
\label{eq:pfd}
\end{equation}
which is $c_{\mathrm D}P_{\mathrm D}+c_{\mathrm{AN}}P_{\mathrm{AN}}\le q_{\mathrm{band}}$; here $c_{\mathrm D}$ and $c_{\mathrm{AN}}$ bound the peak PFD of each component relative to a full-power coherent beam. For $B\ge B_0$ and a flat spectrum, \eqref{eq:pfd} equals the limit on the power in any reference bandwidth; for $B<B_0$ the whole band falls in one reference bandwidth, and the PSD form is the stricter, conservative one. A coherent common stream and a single satellite add all antennas in phase at the focus, so $c_{\mathrm D}=1$. Independent streams add in power, so $c_{\mathrm D}=1/G$. AN spread isotropically over $k$ null directions has $c_{\mathrm{AN}}=1/k$. We fix $q_{\mathrm{ref}}=0.1$ before the evaluation: a full-power coherent beam would exceed the limit tenfold at $w=1$, so the PFD limit, and not the power budget, sets the data power of the coherent stream, which is the regime this comparison targets.

\subsection{Three Architectures}
We compare three architectures that share the PFD limit \eqref{eq:pfd}, the total power, the user's channel information and the same AN options (Fig.~\ref{fig:mechanism}(a)).
\begin{itemize}
\item \emph{Single satellite with AN (S):} one satellite with all $N$ antennas sends one stream. AN lies in the $N-1$ directions orthogonal to the user.
\item \emph{Independent streams with AN (I):} each of the $G$ satellites sends its own Gaussian stream on its beam $\mathbf u_g$; the figures call this architecture non-coherent.
\item \emph{Coherent common stream with AN (C):} the $G$ satellites send one Gaussian stream, phase-aligned at the user.
\end{itemize}
We call S and I the reference architectures, and their selected settings the reference policies. For I and C, the AN can occupy one of three subspaces orthogonal to the user: the within-satellite null modes ($N-G$ directions), the full null space of the user channel ($N-1$ directions), or the between-satellite directions, which are the $G-1$ combinations of the satellite beams $\mathbf u_g$ that cancel at the user. AN is isotropic within the chosen subspace and independent of the data, and $P_{\mathrm{AN}}=0$ is always allowed. The between-satellite AN needs $G-1$ random streams shared by the satellites; the coherent stream needs one shared data stream, and the independent architecture needs $G$.

Because the AN is orthogonal to the user's nominal channel, the user's rates are
\begin{align}
C_{B,\mathrm C}&=\log_2\!\Big(1+\gamma_BP_{\mathrm D}\tfrac{(\sum_gb_g)^2}{G}\Big),\nonumber\\
C_{B,\mathrm I}&=\log_2\!\Big(1+\gamma_BP_{\mathrm D}\tfrac{\|\mathbf b\|^2}{G}\Big),\nonumber\\
C_{B,\mathrm S}&=\log_2\!\big(1+\gamma_BP_{\mathrm D}b_S^2\big),
\label{eq:user-rate}
\end{align}
where $\gamma_B=10^3/w$ is the user's reference SNR, 30~dB at $B=B_0$. The coherent stream gains the factor $(\sum_gb_g)^2/\|\mathbf b\|^2\le G$ over independent streams at equal data power, while \eqref{eq:pfd} charges it $G$ times more PFD per unit power.

Each architecture selects its data power, AN subspace and AN power to maximize the regional metric of Section~\ref{sec:metric} on a design set of 1024 drawn eavesdropper positions, using a bounded search with at most 96 evaluations of the metric. Policies are selected against a single-antenna eavesdropper at the given $U$, including $U=12$ and 18~dB in the threshold study, and kept fixed for all $m$ and $D$, so the transmitter needs no knowledge of either. A coherent reference without AN evaluates the data powers $0.25$, $0.5$ and $1$ times its PFD-limited maximum. All results are then evaluated on a separate test set of 4096 drawn positions; the focal disc of Section~\ref{sec:threat} is removed from both sets. A continuous power optimization on the design set raises the metric by a median of 0.005~bit/s/Hz for C and I and 0.014~bit/s/Hz for S, and by at most 0.10~bit/s/Hz for S.

\subsection{Threat Model}
\label{sec:threat}
The eavesdropper is passive and may be anywhere in an evaluation region around the user. For each geometry, the region is a rectangle centred on the user and aligned with the principal axes of the pairwise differences of the satellites' unit direction vectors to the user, intersected with a disc of radius $0.5h$. Its half-widths are four times the semi-axes of the ellipse on which the delay coherence between satellite pairs at the smallest bandwidth, 5~MHz, falls to 0.5 in a second-order approximation; for collinear layouts both half-widths take the along-baseline value. The same region serves all carriers and bandwidths of a geometry. We remove the focal disc of radius $r_0=cR/(\delta_{\mathrm c}B)$. At $R\approx1000$~km, $r_0$ ranges from 60~m ($\delta_{\mathrm c}=50$~km, $B=100$~MHz) to 60~km ($\delta_{\mathrm c}=1$~km, $B=5$~MHz). Inside this disc the delay differences between satellites stay below $1/B$, so an eavesdropper there shares the user's channel across the band; we treat the disc as the user's own reception area. The eavesdropper has $m$ antennas in a uniform linear array with element spacing $d$ and aperture $D=(m-1)d$, and its thermal noise is white with unit variance. It knows its effective channels and the signal and AN covariances, while the AN samples stay private to the satellites. Its reference SNR is $\gamma_E=\gamma_B10^{U/10}$ with $U\in\{0,6\}$~dB, so $U=6$~dB describes an eavesdropper receiver 6~dB more sensitive than the user's; the threshold study of Section~\ref{sec:two-regime} extends this to $U\in\{12,18\}$~dB and $m\in\{8,16\}$.

The following lemma links the eavesdropper array to the satellite geometry.
\begin{lemma}[Array phase and fringe spacing]
\label{lem:ula}
Let the projections of the $G$ satellites perpendicular to the line of sight be collinear and equally spaced, with adjacent spacing $b_{\mathrm{adj}}$ at slant range $R$, and let the eavesdropper ULA be parallel to this baseline. Under the Fresnel approximation, and up to phase factors that depend only on the satellite or only on the antenna, the phase of satellite $g$ at antenna $k$ is $2\pi kg\,d/\Lambda_{\mathrm{adj}}$ with $\Lambda_{\mathrm{adj}}=\lambda R/b_{\mathrm{adj}}$. Hence the array response is
\begin{equation}
[\mathbf V]_{kg}=e^{j2\pi\rho kg/G},\qquad \rho=\frac{G\,d}{\Lambda_{\mathrm{adj}}},
\label{eq:V}
\end{equation}
for $k=0,\ldots,m-1$ and $g=0,\ldots,G-1$, and the aperture ratio is
\begin{equation}
x\triangleq\frac{(m-1)\rho}{G}=\frac{D}{\Lambda_{\mathrm{adj}}}.
\label{eq:x}
\end{equation}
\end{lemma}
\begin{proof}
Place satellite $g$ at transverse position $gb_{\mathrm{adj}}$ and antenna $k$ at $kd$. The path length is
\begin{equation*}
\begin{aligned}
r_{kg}&=\sqrt{R^2+(gb_{\mathrm{adj}}-kd)^2}\\
&\approx R+\frac{(gb_{\mathrm{adj}})^2}{2R}+\frac{(kd)^2}{2R}-\frac{gk\,b_{\mathrm{adj}}d}{R}.
\end{aligned}
\end{equation*}
The phase $2\pi r_{kg}/\lambda$ therefore contains a satellite term, which multiplies $a_g$, an antenna term, which is a diagonal unitary on the eavesdropper outputs and leaves every log-determinant unchanged, and the cross term $2\pi gk\,b_{\mathrm{adj}}d/(\lambda R)=2\pi gk\,d/\Lambda_{\mathrm{adj}}$. Matching it with $2\pi\rho kg/G$ gives \eqref{eq:V}, and $(m-1)d=D$ gives \eqref{eq:x}.
\end{proof}

Two coherent satellites $b_{\mathrm{adj}}$ apart produce ground fringes with period $\Lambda_{\mathrm{adj}}$, so $x$ measures the eavesdropper aperture in fringes. At $\rho=1$, i.e., element spacing $d=\Lambda_{\mathrm{adj}}/G$, the columns of $\mathbf V$ are orthogonal when $m$ is a multiple of $G$, and the array resolves every satellite. We evaluate $0\le\rho\le1$; $x=0$ is the same-phase limit, in which all antennas see the same satellite phases.

Lemma~\ref{lem:ula} is exact for collinear, equally spaced satellites. For all 24 geometries, including the arc, two-axis and generic layouts, we use \eqref{eq:V} as a parameterized eavesdropper array model: the responses $a_g$, $b_g$ and $q_g$ come from each geometry, and $\rho$ or $x$ sets the phase progression across the eavesdropper array. The parallel orientation is the strongest one for a given $D$: an array rotated by $\theta$ from the baseline sees the projected spacing $d\cos\theta$ and hence the aperture ratio $x\cos\theta$. Oblique viewing shortens the projected baseline, lengthens $R$ and foreshortens a ground array, so the zenith values of Section~\ref{sec:scale} are the smallest ground apertures that reach a given $x$.

With $\mathbf A=\mathbf V\operatorname{diag}(a_0,\ldots,a_{G-1})$, the signal covariances at the eavesdropper are
\begin{equation}
\mathbf D_{\mathrm C}=\frac{(\mathbf A\mathbf 1)(\mathbf A\mathbf 1)^H}{G},\qquad
\mathbf D_{\mathrm I}=\frac{\mathbf A\mathbf A^H}{G},
\label{eq:signal-cov}
\end{equation}
and the three AN covariances, with $\widehat{\mathbf b}=\mathbf b/\|\mathbf b\|$, are
\begin{align}
\mathbf Q_{\mathrm{btw}}&=\frac{\mathbf A\mathbf A^H-(\mathbf A\widehat{\mathbf b})(\mathbf A\widehat{\mathbf b})^H}{G-1},\nonumber\\
\mathbf Q_{\mathrm{win}}&=\frac{\mathbf T_\rho}{G(L-1)},\quad
\mathbf Q_{\mathrm{full}}=\frac{\mathbf A\mathbf A^H+\mathbf T_\rho-(\mathbf A\widehat{\mathbf b})(\mathbf A\widehat{\mathbf b})^H}{N-1}.
\label{eq:an-cov}
\end{align}
Here $\mathbf T_\rho=\sum_gq_g(\mathbf v_g\mathbf v_g^H)\odot\mathbf K_\rho^{(L)}$ collects the within-satellite null modes, $\mathbf v_g$ is column $g$ of $\mathbf V$, and $[\mathbf K_\rho^{(L)}]_{jk}=\sum_{\ell=1}^{L-1}e^{j2\pi\rho(j-k)\ell/L}$ gives these $L-1$ modes phase steps $\rho\ell/L$ across the array. The single satellite has $\mathbf D_{\mathrm S}=|a_S|^2\mathbf1\mathbf1^H$ and $\mathbf Q_{\mathrm S}=q_S\mathbf K_\rho^{(N)}/(N-1)$. For $m=1$ all covariances reduce to the scalar responses \eqref{eq:responses}.

\subsection{Regional Secrecy Metric}
\label{sec:metric}
For architecture $a$ with signal covariance $\mathbf D_a$ and AN covariance $\mathbf Q_a$, the eavesdropper's Gaussian information at point $z$ and frequency $f$ is
\begin{align}
I_{E,a}(z,f)=&\log_2\det\!\left(\mathbf I_m+\gamma_E[P_{\mathrm{AN}}\mathbf Q_a+P_{\mathrm D}\mathbf D_a]\right)\nonumber\\
&-\log_2\det\!\left(\mathbf I_m+\gamma_EP_{\mathrm{AN}}\mathbf Q_a\right).
\label{eq:IE}
\end{align}
The secrecy rate at $z$ is
\begin{equation}
R_a(z)=\Big[C_{B,a}-\frac1B\int_{\mathcal B}I_{E,a}(z,f)\,df\Big]_+,
\label{eq:secrecy}
\end{equation}
in bit/s/Hz. The regional secrecy rate $q_{0.1,a}$ is the 10th percentile of $R_a(z)$ over the eavesdropper positions, drawn uniformly over the evaluation region. It describes the protection that holds for 90\% of the region. The advantage of the coherent architecture in a configuration is
\begin{equation}
\Delta=q_{0.1,\mathrm C}-\max\{q_{0.1,\mathrm S},\,q_{0.1,\mathrm I}\}.
\label{eq:advantage}
\end{equation}
We resample the test positions jointly for all architectures in 128 paired bootstrap replicates and compute $\Delta$ in each. We say that the coherent architecture has an advantage when the lower end of the pointwise 95\% interval is at least $0.15$~bit/s/Hz. This threshold, also fixed before the evaluation, exceeds the quadrature tolerance of 0.02~bit/s/Hz below and the gains of a continuous power optimization reported above, so a counted advantage exceeds both the numerical error and the gain available from a finer power search.

A configuration is one geometry with one carrier and one bandwidth; the 24 geometries give 144 configurations. The frequency integral in \eqref{eq:secrecy} uses a fixed quadrature rule with 512 or 1024 nodes, chosen so that doubling the order changes the rate by less than 0.02~bit/s/Hz.

\begin{table}[t]
\centering
\caption{System Parameters}
\label{tab:params}
\begin{tabular}{ll}
\toprule
Parameter & Value\\
\midrule
Altitude $h$ & $\approx1000$~km\\
Coherent satellites $G$ & 2, 3, 4\\
Cluster diameter / $h$ & 0.001, 0.01, 0.05\\
Total transmit antennas $N$ & 192\\
Carrier $f_c$ & 2~GHz (S), 20~GHz (Ka)\\
Signal bandwidth $B$ & 5, 20, 100~MHz\\
PFD reference bandwidth $B_0$ & 20~MHz\\
PFD limit $q_{\mathrm{ref}}$ (normalized) & 0.1\\
User reference SNR $\gamma_B$ at $B_0$ & 30~dB\\
Eavesdropper SNR offset $U$ & 0, 6 (12, 18)~dB\\
Eavesdropper antennas $m$ & 1--4 (8, 16)\\
Positions per configuration & 1024 design, 4096 test\\
Advantage threshold & 0.15~bit/s/Hz, paired 95\%\\
\bottomrule
\end{tabular}
\end{table}

\section{Two Regimes for a Multi-Antenna Eavesdropper}
\label{sec:analysis}
\begin{figure*}[t]
\centering\includegraphics[width=.82\textwidth]{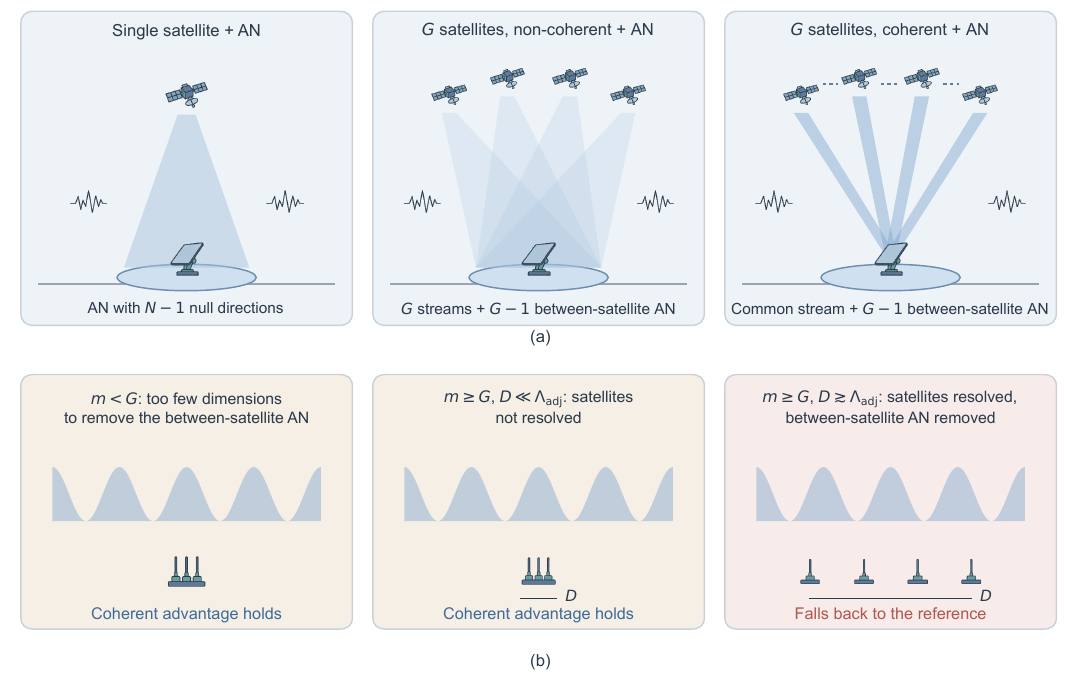}
\caption{Architectures and eavesdropper regimes. (a) The three architectures under one PFD limit, each drawn with its typical AN placement; the multi-satellite architectures choose among the same three AN subspaces (Section~\ref{sec:model}). The common stream leaves $G-1$ between-satellite directions for AN. (b) The two regimes of Section~\ref{sec:analysis}. With $m<G$ antennas, the between-satellite AN fills every eavesdropper dimension. With $m\ge G$ and an aperture well below the fringe spacing $\Lambda_{\mathrm{adj}}$, the satellites remain unresolved and the advantage holds. With $D\gtrsim\Lambda_{\mathrm{adj}}$, the eavesdropper resolves the satellites, removes the AN, and the coherent scheme falls back to the level of the reference schemes.}
\label{fig:mechanism}
\end{figure*}

This section explains when a multi-antenna eavesdropper can remove the between-satellite AN (Fig.~\ref{fig:mechanism}(b)). We study the coherent architecture with between-satellite AN, which the optimized coherent policy uses in 130 of the 136 configurations with an advantage; the remaining six use full null-space AN. Write $\mathbf T=\mathbf V\operatorname{diag}(\mathbf a)$, $\mathbf b_0=\mathbf b/\|\mathbf b\|$ and $\mathbf P=\mathbf I-\mathbf b_0\mathbf b_0^H$. By \eqref{eq:signal-cov} and \eqref{eq:an-cov}, the AN and signal covariances at the eavesdropper are
\begin{equation}
\mathbf Q=\frac{\mathbf T\mathbf P\mathbf T^H}{G-1},\qquad
\mathbf S=\mathbf s\mathbf s^H,\quad \mathbf s=\frac{\mathbf T\mathbf1}{\sqrt G}.
\label{eq:QS}
\end{equation}
For fixed $\mathbf Q$ and $\mathbf S$, the leaked information \eqref{eq:IE} at reference SNR $t=\gamma_E$ is
\begin{equation}
I(t)=\log_2\!\Big(1+tP_{\mathrm D}\,\mathbf s^H(\mathbf I+tP_{\mathrm{AN}}\mathbf Q)^{-1}\mathbf s\Big)
\label{eq:It}
\end{equation}
by the matrix determinant lemma. The user's rate \eqref{eq:user-rate} grows as $\log_2 t$. The question is whether $I(t)$ also grows. We assume $0<\rho\le1$, nonzero responses $a_g$ and positive data and AN powers. Then the nodes $e^{j2\pi\rho g/G}$ are distinct and $\operatorname{rank}\mathbf V=\min(m,G)$.

\subsection{Regime (i): Fewer Antennas Than Satellites}
\begin{proposition}[AN coverage for $m<G$]
\label{prop:coverage}
Let $m<G$, $\mathcal R=\operatorname{range}(\mathbf T^H)$ and $\eta=1-\|\Pi_{\mathcal R}\mathbf b_0\|^2$, where $\Pi_{\mathcal R}$ is the orthogonal projector onto $\mathcal R$. Then:
\begin{enumerate}
\item[(i)] $\mathbf Q$ is positive definite if and only if $\eta>0$, and then $\lambda_{\min}(\mathbf Q)\ge\eta\,s_m(\mathbf T)^2/(G-1)$, where $s_m$ is the smallest singular value;
\item[(ii)] if $\eta>0$, the leaked information increases with $t$ and stays below a finite limit:
\begin{equation}
I(t)\le\log_2\!\Big(1+\frac{P_{\mathrm D}}{P_{\mathrm{AN}}}\,\frac{(G-1)\|\mathbf T\mathbf1\|^2}{G\,\eta\,s_m(\mathbf T)^2}\Big).
\label{eq:Ibound}
\end{equation}
\end{enumerate}
\end{proposition}
\begin{proof}
(i) For any $\mathbf y$, $(G-1)\mathbf y^H\mathbf Q\mathbf y=\|\mathbf P\mathbf T^H\mathbf y\|^2$. Because $m<G$ and $\mathbf V$ has rank $m$, $\mathbf T^H$ maps the output space one-to-one onto $\mathcal R$. The projector $\mathbf P$ has a nontrivial kernel on $\mathcal R$ exactly when $\mathbf b_0\in\mathcal R$, i.e., $\eta=0$. For $\mathbf z\in\mathcal R$, $\|\mathbf P\mathbf z\|^2=\|\mathbf z\|^2-|\mathbf b_0^H\mathbf z|^2\ge\eta\|\mathbf z\|^2$, and $\|\mathbf T^H\mathbf y\|\ge s_m(\mathbf T)\|\mathbf y\|$. (ii) $I(t)$ increases with $t$ because $t(\mathbf I+tP_{\mathrm{AN}}\mathbf Q)^{-1}$ does. Since $t(\mathbf I+tP_{\mathrm{AN}}\mathbf Q)^{-1}\preceq(P_{\mathrm{AN}}\mathbf Q)^{-1}$, the argument of the logarithm in \eqref{eq:It} is at most $1+(P_{\mathrm D}/P_{\mathrm{AN}})\|\mathbf s\|^2/\lambda_{\min}(\mathbf Q)$; inserting (i) gives \eqref{eq:Ibound}.
\end{proof}

Proposition~\ref{prop:coverage} is the satellite form of the classical AN condition~\cite{goel2008artificial}: the between-satellite AN fills every dimension of an eavesdropper with fewer antennas than coherent satellites, so its information saturates while the user's rate keeps growing. The condition $\eta>0$ requires the user direction $\mathbf b_0$ to lie partly outside the $m$-dimensional space seen by the eavesdropper. It holds for generic responses. A symmetric example shows its role: for $m=2$, $G=3$, $\rho=1$, unit responses and $\mathbf b_0=\mathbf1/\sqrt3$, $\mathbf Q=\operatorname{diag}(0,3/2)$ and $\mathbf S=\operatorname{diag}(3,0)$, so the signal falls in the null of the AN.

\subsection{Regime (ii): At Least as Many Antennas as Satellites}
For $m\ge G$, $\mathbf V$ has full column rank and the eavesdropper sees all $G$ satellite directions. Let $\mathbf H=\mathbf T^H\mathbf T$ and split $\mathbf s=\mathbf s_\parallel+\mathbf s_\perp$ with $\mathbf s_\parallel\in\operatorname{range}(\mathbf Q)$ and $\mathbf s_\perp\perp\operatorname{range}(\mathbf Q)$.

\begin{proposition}[Signal outside the AN for $m\ge G$]
\label{prop:small}
Let $m\ge G$. Then:
\begin{enumerate}
\item[(i)] $\operatorname{rank}\mathbf Q=G-1$ and $\operatorname{rank}(\mathbf Q+\mathbf S)-\operatorname{rank}\mathbf Q=\mathbf 1\{\mathbf b_0^H\mathbf1\ne0\}$; since $\mathbf b$ is real and positive, the signal adds one dimension outside the AN;
\item[(ii)] the energy of that component is
\begin{equation}
E_\perp=\|\mathbf s_\perp\|^2=\frac{|\mathbf b_0^H\mathbf1|^2}{G\,\mathbf b_0^H\mathbf H^{-1}\mathbf b_0},
\label{eq:Eperp}
\end{equation}
and the leaked information obeys
\begin{equation}
I(t)\le\log_2\!\Big(1+\frac{P_{\mathrm D}}{P_{\mathrm{AN}}}\mathbf s_\parallel^H\mathbf Q^{+}\mathbf s_\parallel\Big)+\log_2\!\big(1+tP_{\mathrm D}E_\perp\big);
\label{eq:Isplit}
\end{equation}
\item[(iii)] write $\mathbf V$ in the form $[\mathbf V]_{kg}=e^{j2\pi xkg/(m-1)}$ of \eqref{eq:x}, and let $\kappa=G-1$, $\alpha=2\pi/(m-1)$, $v_g=(-1)^{\kappa-g}\binom{\kappa}{g}$, $\mathbf c=\operatorname{diag}(\mathbf a)^{-H}\mathbf b_0$, and $\mathbf h$ the component of $[0^\kappa,1^\kappa,\ldots,(m-1)^\kappa]^T$ orthogonal to the vectors $[k^r]_{k=0}^{m-1}$, $r<\kappa$. If
\begin{equation}
\zeta=\frac{|\mathbf v^H\mathbf c|^2}{\alpha^{2\kappa}\|\mathbf h\|^2}>0,
\quad\text{then}\quad
E_\perp(x)\sim\frac{|\mathbf b_0^H\mathbf1|^2}{G\,\zeta}\,x^{2(G-1)}
\label{eq:smallx}
\end{equation}
as $x\to0$.
\end{enumerate}
\end{proposition}
\begin{proof}
(i) $\mathbf T$ is one-to-one, so $\operatorname{range}\mathbf Q=\mathbf T(\mathbf b_0^\perp)$ has dimension $G-1$, and $\mathbf T\mathbf1\in\mathbf T(\mathbf b_0^\perp)$ exactly when $\mathbf b_0^H\mathbf1=0$.
(ii) $E_\perp$ is the squared distance from $\mathbf T\mathbf1/\sqrt G$ to $\mathbf T(\mathbf b_0^\perp)$, i.e., $G^{-1}\min_{\mathbf z:\,\mathbf b_0^H\mathbf z=\mathbf b_0^H\mathbf1}\mathbf z^H\mathbf H\mathbf z$, which equals \eqref{eq:Eperp} by the Cauchy--Schwarz inequality in the metric $\mathbf H$. Because $\mathbf s_\perp$ lies in the kernel of $\mathbf Q$, $(\mathbf I+tP_{\mathrm{AN}}\mathbf Q)^{-1}\mathbf s_\perp=\mathbf s_\perp$, and the quadratic form in \eqref{eq:It} splits into $\mathbf s_\parallel^H(\mathbf I+tP_{\mathrm{AN}}\mathbf Q)^{-1}\mathbf s_\parallel+E_\perp$. The first term is at most $\mathbf s_\parallel^H\mathbf Q^+\mathbf s_\parallel/(tP_{\mathrm{AN}})$, and $\log_2(1+u+w)\le\log_2(1+u)+\log_2(1+w)$ gives \eqref{eq:Isplit}.
(iii) Let $W_{rg}=g^r$ and $J_{kr}=k^r$ for $r=0,\ldots,\kappa$, and $\mathbf D_x=\operatorname{diag}[(j\alpha x)^r/r!]$. A Taylor expansion of the exponentials shows that $\mathbf F(x)=\mathbf V\mathbf W^{-1}\mathbf D_x^{-1}\to\mathbf J$ as $x\to0$. Hence $x^{2\kappa}(\mathbf V^H\mathbf V)^{-1}\to\mathbf v\mathbf v^H/(\alpha^{2\kappa}\|\mathbf h\|^2)$, because only the $(\kappa,\kappa)$ entry survives, the finite-difference identity gives $\mathbf W^{-1}\mathbf e_\kappa=\mathbf v/\kappa!$, and the Schur complement gives $[(\mathbf J^H\mathbf J)^{-1}]_{\kappa\kappa}=1/\|\mathbf h\|^2$. Then $x^{2\kappa}\mathbf b_0^H\mathbf H^{-1}\mathbf b_0\to\zeta$, and \eqref{eq:Eperp} gives \eqref{eq:smallx}.
\end{proof}

Proposition~\ref{prop:small} explains regime (ii). An eavesdropper with $m\ge G$ antennas sees one signal dimension outside the AN, so its information can grow as $\log_2 t$ and remove the secrecy rate. The growth term in \eqref{eq:Isplit} is weighted by $E_\perp$, which vanishes as $x^{2(G-1)}$ for a small aperture. The leakage stays small while $\gamma_EP_{\mathrm D}E_\perp(x)\ll1$. Two consequences follow. A larger cluster tolerates a larger aperture, because the exponent $2(G-1)$ grows with $G$. A more sensitive eavesdropper (larger $U$) needs a smaller aperture to break the scheme. The condition $\zeta>0$ excludes symmetric cases: with unit responses and $\mathbf b_0=\mathbf1/\sqrt G$, $\mathbf v^H\mathbf c=0$ and $E_\perp$ follows a different order.

Both propositions are sufficient conditions on the eavesdropper covariances. The finite secrecy rates also depend on the responses $\mathbf a$ and $\mathbf b$, the AN power and the reference schemes, so the design rule below combines the propositions with the evaluated grid.

\subsection{Design Rule}
\begin{designrule}[Antenna count and aperture]
\label{rule:two-regime}
Consider $G$ coherent satellites with adjacent spacing $b_{\mathrm{adj}}$ at slant range $R$, using between-satellite AN, and an eavesdropper with $m$ antennas, element spacing $0<\rho\le1$ and aperture $D$.
\begin{enumerate}
\item[(i)] If $m<G$ and $\eta>0$, the between-satellite AN covers all eavesdropper dimensions (Proposition~\ref{prop:coverage}), and the regional advantage holds at every evaluated aperture up to $D=(m-1)\Lambda_{\mathrm{adj}}/G$.
\item[(ii)] If $m\ge G$, the leakage grows with the aperture through the term $\gamma_EP_{\mathrm D}E_\perp(x)$ of Proposition~\ref{prop:small}. For $G\in\{3,4\}$ and every evaluated eavesdropper with $G\le m\le16$ antennas and $U\le18$~dB, the advantage holds in most configurations while
\begin{equation}
D\le\frac{\Lambda_{\mathrm{adj}}}{10}=\frac{\lambda R}{10\,b_{\mathrm{adj}}}\qquad(G\in\{3,4\}),
\label{eq:rule}
\end{equation}
and for $U\le6$~dB the limit relaxes to about $\Lambda_{\mathrm{adj}}/4$. For $G=2$ and $m=4$, the advantage holds at $D\le\Lambda_{\mathrm{adj}}/10$ in all 36 configurations at $U=0$~dB and in 26 of 36 at $U=6$~dB. It is lost as $\rho$ approaches 1.
\end{enumerate}
\end{designrule}
The limits in (ii) are observed values on the grids of Section~\ref{sec:two-regime} ($m\in\{4,8,16\}$ and $U\in\{0,6,12,18\}$~dB for $G\in\{3,4\}$; $m=4$ and $U\in\{0,6\}$~dB for $G=2$). Between $m=4$ and $m=16$ the limit moves by at most one grid interval, less than a square-root decrease with $m$ would give: on this grid the loss of the advantage is set mainly by the aperture ratio and the eavesdropper SNR, and only weakly by the antenna count.

A designer facing an eavesdropper class with at most $m_{\max}$ antennas can choose $G>m_{\max}$, which places every such eavesdropper in regime (i). For larger arrays, the designer chooses the carrier and cluster size so that the limit of regime (ii) exceeds the largest credible eavesdropper aperture (Section~\ref{sec:scale}).

\subsection{Phase Error and AN Leakage at the User}
\label{sec:phase}
Coherent transmission requires carrier-phase alignment across satellites. A residual phase $\phi_g$ on satellite $g$ moves the between-satellite AN out of the user's nominal null. Let $p_g=b_g^2/\|\mathbf b\|^2$ and define the leakage, normalized by the nominal user channel power, as
\begin{equation}
\ell_\phi=1-\Big|\sum_gp_ge^{j\phi_g}\Big|^2.
\label{eq:leak}
\end{equation}
\begin{proposition}[Phase leakage]
\label{prop:phase}
For zero-mean jointly Gaussian phases with covariance $\boldsymbol\Sigma$,
\begin{equation}
\mathbb E\,\ell_\phi=1-\sum_{g,h}p_gp_h\,e^{-(\Sigma_{gg}+\Sigma_{hh}-2\Sigma_{gh})/2}.
\label{eq:phase-general}
\end{equation}
For independent phases with standard deviation $\sigma$ (in radians),
\begin{equation}
\mathbb E\,\ell_\phi=\big(1-e^{-\sigma^2}\big)\Big(1-\sum_gp_g^2\Big).
\label{eq:phase-iid}
\end{equation}
\end{proposition}
\begin{proof}
Expanding the squared modulus in \eqref{eq:leak} gives the terms $p_gp_he^{j(\phi_g-\phi_h)}$. The Gaussian characteristic function gives $\mathbb E\,e^{j(\phi_g-\phi_h)}=e^{-\operatorname{Var}(\phi_g-\phi_h)/2}$, which yields \eqref{eq:phase-general}. Independent phases give $\operatorname{Var}(\phi_g-\phi_h)=2\sigma^2$ for $g\ne h$, which yields \eqref{eq:phase-iid}.
\end{proof}
For small phases, $\mathbb E\,\ell_\phi\approx\sigma^2(1-\sum_gp_g^2)$, so the leakage grows quadratically with the phase error and vanishes for a common phase rotation. The AN power that reaches the user is $\|\mathbf b\|^2\ell_\phi P_{\mathrm{AN}}/(G-1)$ for between-satellite AN and $\|\mathbf b\|^2\ell_\phi P_{\mathrm{AN}}/(N-1)$ for full null-space AN. A designer can use \eqref{eq:phase-iid} to cap the AN power for a given synchronization accuracy.

\section{Numerical Results}
\label{sec:results}

\begin{figure*}[t]
\centering\includegraphics[width=\textwidth]{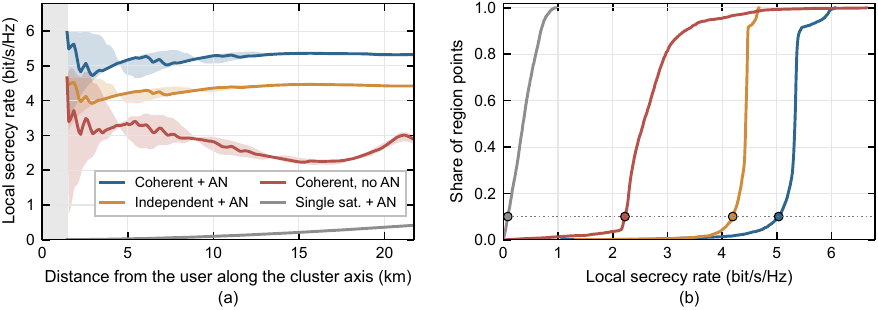}
\caption{Local secrecy rate of one four-satellite configuration (arc layout, cluster diameter 10~km, 20~GHz, 20~MHz, $U=0$~dB) with a single-antenna eavesdropper and the policies of Section~\ref{sec:model}. (a) Along the cluster axis (the first principal axis of the region) through the user, sampled every 0.5~m; lines: median and shading: range within each 100~m bin; grey: excluded focal disc of radius 1.5~km. (b) Cumulative distribution over the 4080 region points that define $q_{0.1}$; markers: the 10th percentile, $q_{0.1}=0.08$, 2.22, 4.19 and 5.03~bit/s/Hz for the single satellite, coherent transmission without AN, independent streams and coherent transmission with AN.}
\label{fig:local}
\end{figure*}

\begin{figure}[t]
\centering\includegraphics[width=\columnwidth]{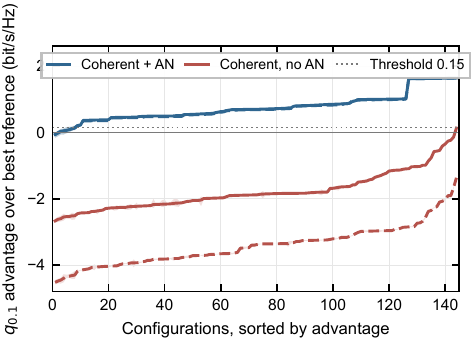}
\caption{Advantage of the coherent architecture over the better of the single-satellite and independent-stream architectures for a single-antenna eavesdropper, 144 configurations, each curve sorted by its own value. Solid lines: $U=0$~dB; dashed lines: $U=6$~dB; shading: paired 95\% intervals. With AN, the advantage exceeds the 0.15~bit/s/Hz threshold in 136 configurations; without AN, it stays below the threshold in all of them.}
\label{fig:main}
\end{figure}

\begin{table*}[t]
\centering
\caption{Configurations in Which Coherent Transmission With AN Has an Advantage (Paired 95\% Lower Bound $\ge0.15$~bit/s/Hz Over the Better Reference Architecture)}
\label{tab:counts}
\footnotesize\setlength{\tabcolsep}{3.5pt}
\begin{tabular}{llccc}
\toprule
Comparison & Eavesdropper & Total & $U=0$~dB & $U=6$~dB\\
\midrule
\multicolumn{5}{l}{\emph{Main comparison}}\\
Coherent with AN & $m=1$ & 144 & 136 & 136\\
Coherent without AN & $m=1$ & 144 & 0 & 0\\
\midrule
\multicolumn{5}{l}{\emph{Re-optimized reference schemes ($w=1$, 20~GHz)}}\\
Reference, AN covariance in beam span & $m=1$ / $m=2$, $\rho=1$ & 24 & 24 / 18 & 24 / 18\\
Reference, full null-space AN & $m=1$ / $m=2$, $\rho=1$ & 24 & 23 / 18 & 22 / 18\\
Reference, added within-satellite AN & $m=1$ / $m=2$, $\rho=1$ & 24 & 24 / 18 & 24 / 18\\
Both sides re-optimized & $m=1$ / $m=2$, $\rho=1$ & 24 & 23 [23--24] / 18 [18--19] & 23 [23--24] / 17 [17--18]\\
\midrule
\multicolumn{5}{l}{\emph{Eavesdropper antennas and aperture}}\\
Aperture ratio $x=0.1$ & $m=4$ & 136 & 136 & 126\\
Aperture ratio $x=0.25$ & $m=4$ & 136 & 126 & 98\\
Aperture ratio $x=0.5$ & $m=4$ & 136 & 73 & 8\\
Element spacing $\rho=1$ & $m=4$ & 136 & 4 & 0\\
Element spacing $\rho=1$ & $m=2$ & 136 & 102 & 100\\
Out-of-sample, $G=4$ (expected $\ge40$) & $m=3$, $\rho=1$ & 50 & 50 & 49\\
Out-of-sample, $G=2,3$ (expected $\le10$) & $m=3$, $\rho=1$ & 86 & 4 & 0\\
\bottomrule
\end{tabular}\\[1mm]
\parbox{\textwidth}{\footnotesize The 136 configurations are those with an advantage in the main comparison at both $U$ (36, 50 and 50 for $G=2,3,4$). The re-optimization rows use one configuration per geometry. The joint re-optimization covers 23 geometries; its brackets give the range when the 24th, a four-satellite geometry, is counted as either outcome. Two antennas at $\rho=1$ resolve two satellites ($m=G$) and leave three or four satellites unresolved ($m<G$).}
\end{table*}

\subsection{Coherent Transmission With AN Beats the Best Reference Architecture}
We first ask whether coherence helps once all architectures share the PFD limit, power budget and AN options. It does: with a single-antenna eavesdropper, coherent transmission with AN has an advantage in 136 of 144 configurations at each $U$, with differences of up to 1.64~bit/s/Hz (Fig.~\ref{fig:main}). The single satellite is the better reference in 10 configurations at each $U$, all with the 1~km cluster and 5~MHz bandwidth, and coherent transmission with AN still has the higher $q_{0.1}$ in 8 of them. The advantage holds in all 54 configurations from the nine additional geometries.

Fig.~\ref{fig:local} shows the local secrecy rate behind this metric for one four-satellite configuration. Along the cluster axis, the rate of both multi-satellite architectures oscillates with the adjacent-satellite fringes, of period $\Lambda_{\mathrm{adj}}=4.5$~m here, within about 10~km of the user, where an eavesdropper can sit at points with nearly the same inter-satellite phases as the user; farther away the fringes average out over the signal bandwidth and the rate levels off (Fig.~\ref{fig:local}(a)). Over the region, coherent transmission with AN keeps the local rate at or above 5~bit/s/Hz at 91\% of the points, against medians of 4.43~bit/s/Hz for independent streams and 0.36~bit/s/Hz for the single satellite, and has the highest 10th percentile (Fig.~\ref{fig:local}(b)).

AN is necessary for this gain. Without AN, coherent transmission stays below the threshold in all 144 configurations, and at $U=6$~dB it trails the better reference architecture by 1.37 to 4.52~bit/s/Hz (red curves in Fig.~\ref{fig:main}). Under the PFD limit, coherence alone concentrates data at the focus but leaves the region outside it open to the eavesdropper; in Fig.~\ref{fig:local}(b) the local rate without AN has a median of 2.56~bit/s/Hz.

\subsection{Between-Satellite AN and the Rank-One Common Stream}
\begin{figure*}[t]
\centering\includegraphics[width=\textwidth]{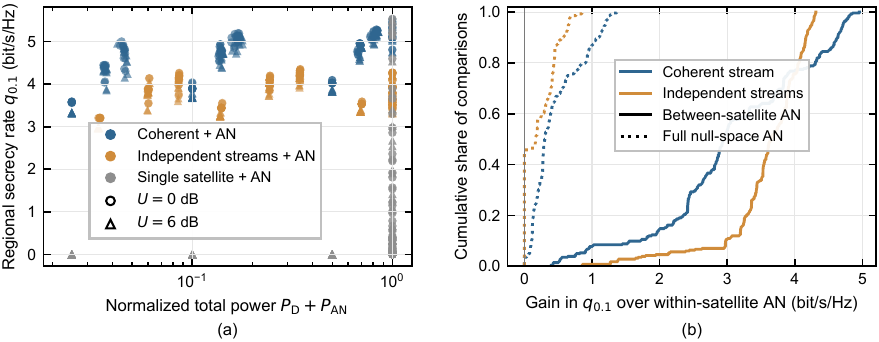}
\caption{Sources of the coherent gain for a single-antenna eavesdropper. (a) Regional secrecy rate $q_{0.1}$ versus the normalized total transmit power $P_{\mathrm D}+P_{\mathrm{AN}}$ of the selected policy, 144 configurations per architecture; circles: $U=0$~dB, triangles: $U=6$~dB. (b) Cumulative distribution of the gain in $q_{0.1}$ when within-satellite AN is replaced by between-satellite or full null-space AN at the same data and AN powers, 284 comparisons per curve (the 142 configurations with stored matched-AN outputs, two values of $U$).}
\label{fig:gain}
\end{figure*}

To find the source of the gain, we hold the data and AN powers fixed and change only the AN subspace. Between-satellite AN raises the regional rate over within-satellite AN in all 568 matched comparisons (the 142 configurations with stored matched-AN outputs, two data architectures, two values of $U$), by a median of about 3 to 3.7~bit/s/Hz (Fig.~\ref{fig:gain}(b)). Full null-space AN spreads the same power over $N-1$ directions and gains a few tenths of a bit/s/Hz. Concentrating the AN in the $G-1$ between-satellite directions is therefore what makes it effective across the region. Both multi-satellite architectures select this subspace: among the 136 configurations with an advantage, the coherent policy uses it in 130 and the independent-stream policy in 134 at each $U$, with full null-space AN otherwise. The coherent gain over independent streams therefore comes from the data stream. A rank-one common stream adds coherently at the user, so in 134 of these 136 configurations the coherent policy reaches a higher user rate (median gain 0.47~bit/s/Hz) with a median of 0.61 times the data power of independent streams, and less data power reaches the region.

The PFD limit also changes how much power each architecture uses (Fig.~\ref{fig:gain}(a)). The coherent policies with AN use a median total power of 0.17, about half that of independent streams, and still reach a median regional rate about 0.9~bit/s/Hz higher. Because \eqref{eq:pfd} charges a coherent stream $G$ times more PFD per unit power, the coherent scheme meets the limit at lower power, and its secrecy gain comes from where the power is placed.

\begin{figure}[t]
\centering\includegraphics[width=\columnwidth]{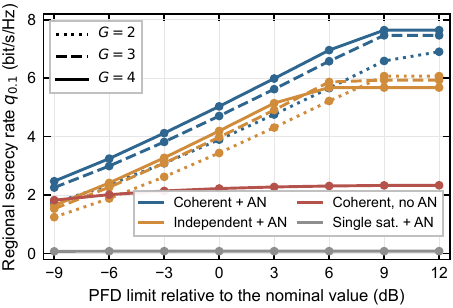}
\caption{Regional secrecy rate $q_{0.1}$ versus the PFD limit $q_{\mathrm{ref}}$, relative to its nominal value in Table~\ref{tab:params}, for one configuration per satellite count (arc layout, cluster diameter 10~km, 20~GHz, 20~MHz, $U=0$~dB) and a single-antenna eavesdropper. Every architecture re-selects its policy at each limit. The curves without AN and for the single satellite are for $G=4$.}
\label{fig:pfd}
\end{figure}

The advantage holds across PFD limits (Fig.~\ref{fig:pfd}). For one configuration per satellite count, we scale $q_{\mathrm{ref}}$ from 9~dB below to 12~dB above its nominal value and re-select every policy. The coherent scheme with AN gains 0.6--1.0~bit/s/Hz per 3~dB up to $+6$~dB and stays 0.45--0.85~bit/s/Hz above independent streams from $-9$ to $+3$~dB. At looser limits both schemes reach the total power budget and level off, independent streams from $+6$~dB for three and four satellites and $+9$~dB for two and the coherent scheme one step later, and the lead of three and four satellites grows to 1.3--2.0~bit/s/Hz. Coherent transmission without AN and the single satellite gain little from a looser limit.

\subsection{The Gain Holds Against Re-Optimized Reference Schemes}
The policies of Section~\ref{sec:model} fix the beam directions and use isotropic AN. To test whether this choice favours the coherent scheme, we re-optimize the reference schemes on one configuration per geometry ($w=1$, 20~GHz), keeping the PFD limit, power budget and information the same. The three classes are: independent beam powers with a full AN covariance in the span of the satellite beams; independent per-satellite data covariances with AN over the user's full null space, where the directions outside the beam span are represented by a DFT basis; and the reference policy with within-satellite AN added up to the power and PFD limits. Against all three, the single-antenna advantage holds in 22 to 24 of 24 configurations (Table~\ref{tab:counts}). When both sides are re-optimized with the same information (three starts, 40 update cycles each), the advantage holds in all 23 jointly re-optimized geometries; the 24th, a four-satellite geometry, has no joint re-optimization result, and counting it as either outcome changes each count by at most one (Table~\ref{tab:counts}).

A two-antenna eavesdropper at $\rho=1$ lowers these counts to 17--18 of 24 for the jointly re-optimized schemes, and the losses fall on the two-satellite configurations: one of six keeps the advantage at $U=0$~dB and none at $U=6$~dB, while all nine three-satellite and all eight jointly re-optimized four-satellite configurations keep it. This is the split of Design Rule~\ref{rule:two-regime}: two antennas resolve two satellites ($m=G$) and leave three or four satellites unresolved ($m<G$).

\subsection{Two Regimes Set by Antenna Count and Aperture}
\label{sec:two-regime}
\begin{figure*}[t]
\centering\includegraphics[width=\textwidth]{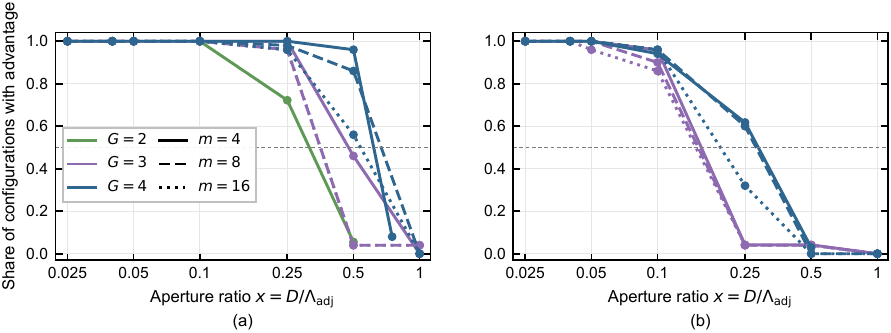}
\caption{Share of the configurations that keep the advantage, out of 36, 50 and 50 for $G=2$, 3 and 4. (a), (b) Versus the aperture ratio $x=D/\Lambda_{\mathrm{adj}}$ for $m=4$, 8 and 16 eavesdropper antennas at $U=0$ and 18~dB; two satellites were evaluated with $m=4$ and $U\le6$~dB only. Some four-antenna configurations lack a result; for these curves the share is taken over the evaluated ones.}
\label{fig:regimes}
\end{figure*}

We test Design Rule~\ref{rule:two-regime} first in regime (ii), with a four-antenna eavesdropper. For three and four satellites, the advantage holds in at least 48 of 50 configurations at $x=0.25$ for both $U$, and it falls to at most 8\% at $\rho=1$, the last point of each four-antenna curve ($x=3/G$; Fig.~\ref{fig:regimes}(a) for $U=0$~dB and Table~\ref{tab:counts}). Two satellites need a smaller aperture, about $x=0.1$, and at $U=6$~dB 2 of 36 keep the advantage at $x=0.25$ (counts in Table~\ref{tab:counts}). The ordering $G=2<3<4$ and the earlier loss at $U=6$~dB follow the $x^{2(G-1)}$ leakage and the $\gamma_E$ weighting in Proposition~\ref{prop:small}.

The antenna count sets the regime at $\rho=1$ (Table~\ref{tab:counts}). Pooling $m=2$, 3 and 4 with both values of $U$, the advantage holds in 99--100\% of the configurations where $m<G$ and in 0--4\% where $m\ge G$. Against a two-antenna eavesdropper, three or four satellites keep the advantage in all 50 configurations at every evaluated spacing $\rho\in\{0.1,0.25,0.5,0.75,1\}$ and both $U$.

We then evaluated the rule out of sample, on a three-antenna eavesdropper at $\rho=1$, a case outside the grid used to form it. The rule implies that the four-satellite configurations ($m<G$) keep the advantage and the two- and three-satellite configurations ($m\ge G$) lose it; the expected counts, at least 40 of 50 and at most 10 of 86, were fixed before the evaluation. The outcome was 50 and 49 of 50 for four satellites, and 4 and 0 of 86 for two and three satellites, at $U=0$ and 6~dB (Table~\ref{tab:counts}).

We then extend regime (ii) to larger and more sensitive eavesdroppers, with $m\in\{4,8,16\}$ and $U\in\{0,6,12,18\}$~dB for three and four satellites (Fig.~\ref{fig:regimes}(a), (b)). In every case the share of configurations with an advantage falls through one half between two grid points of $x$, which bracket the crossing $x^*$. This crossing depends only weakly on $m$: its intervals for $m=4$, 8 and 16 coincide or overlap in seven of the eight $(G,U)$ cases and differ by one grid step for $G=4$ at $U=18$~dB, although within an interval the share falls with $m$ (Fig.~\ref{fig:regimes}(a), (b)). It falls mildly with the eavesdropper SNR: $x^*$ lies in $[0.25,0.5]$ at $U\le6$~dB, or higher for four satellites at $U=0$~dB, and in $[0.1,0.25]$ at $U=12$--18~dB for three satellites, while four satellites mostly stay in $[0.25,0.5]$. The crossing is at least 0.1 everywhere, and at $x=0.1$ the advantage holds in at least 86\% of the evaluated configurations. This gives the tenth-spacing limit of Design Rule~\ref{rule:two-regime}(ii).

\subsection{Physical Scale of the Aperture Condition}
\label{sec:scale}
As an illustration, consider zenith geometry ($R \approx h \approx 1000$~km) and $G=4$ equally spaced satellites, so that the adjacent spacing is the cluster diameter divided by $G-1$. Table~\ref{tab:scale} lists the adjacent-satellite fringe spacing $\Lambda_{\mathrm{adj}}=\lambda R/b_{\mathrm{adj}}$ and the eavesdropper aperture $D=x\Lambda_{\mathrm{adj}}$ at the two limits of Design Rule~\ref{rule:two-regime}(ii), $x=0.1$ and $x=0.25$.
At $x=0.1$, a compact cluster at 2~GHz places the aperture limit at about 45~m, whereas a wide cluster at 20~GHz brings it down to about 9~cm. The carrier frequency and the cluster size are therefore design parameters for protection. For equally spaced satellites, $r_0=f_c\Lambda_{\mathrm{adj}}/((G-1)B)$, so the carrier-to-bandwidth ratio ties the focal disc to the aperture limit.
\begin{table}[t]
\centering
\caption{Adjacent-Satellite Fringe Spacing and the Eavesdropper Aperture $D=x\Lambda_{\mathrm{adj}}$ ($G=4$, $h\approx1000$~km, Zenith)}
\label{tab:scale}
\begin{tabular}{lcccc}
\toprule
Carrier & Cluster diameter & $\Lambda_{\mathrm{adj}}$ & $x=0.1$ & $x=0.25$ \\
\midrule
2 GHz  & 1 km    & 450 m  & 45 m   & 112 m \\
2 GHz  & 10 km   & 45 m   & 4.5 m  & 11 m \\
2 GHz  & 50 km   & 9.0 m  & 0.90 m & 2.2 m \\
20 GHz & 1 km    & 45 m   & 4.5 m  & 11 m \\
20 GHz & 10 km   & 4.5 m  & 0.45 m & 1.1 m \\
20 GHz & 50 km   & 0.90 m & 9.0 cm & 0.22 m \\
\bottomrule
\end{tabular}
\end{table}

\subsection{A Sub-Resolution Eavesdropper Array Widens the Relative Gap}
\begin{figure}[t]
\centering\includegraphics[width=\columnwidth]{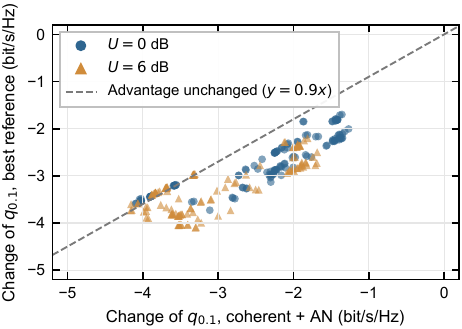}
\caption{Change of the regional secrecy rate $q_{0.1}$ from a single-antenna to a four-antenna eavesdropper at $\rho=0.25$ ($x=0.75/G$) for the coherent architecture (horizontal) and the better reference architecture (vertical), 136 configurations per $U$. The coherent architecture is charged a time loss $\tau=10\%$ in both cases, so its advantage is unchanged on the dashed line (vertical change equal to 0.9 times the horizontal change). Points below the line have a larger coherent advantage with four antennas.}
\label{fig:absrel}
\end{figure}

A sub-resolution array lowers every architecture's secrecy rate, so we check how the relative advantage behaves in absolute terms. We move from one antenna to four antennas at $\rho=0.25$ ($x=0.75/G$), with the coherent architecture charged the time loss $\tau=10\%$ of Section~\ref{sec:sync} in both cases. The regional rates of both the coherent and the better reference architecture fall in all 136 configurations, yet their difference grows in 70--75\% of them, by a median of 0.5--0.6~bit/s/Hz (Fig.~\ref{fig:absrel}). The eavesdropper information explains this change: the extra antennas raise the regional mean eavesdropper information by a median of 2.49 and 3.75~bit/s/Hz for independent streams at $U=0$ and 6~dB, against 2.05 and 3.25~bit/s/Hz for the common stream, and by more for independent streams in every configuration. In most configurations a sub-resolution eavesdropper array therefore lowers the better reference rate more than the coherent rate, while the absolute protection of every architecture falls.

\subsection{Synchronization Costs}\label{sec:sync}
\begin{figure*}[t]
\centering\includegraphics[width=\textwidth]{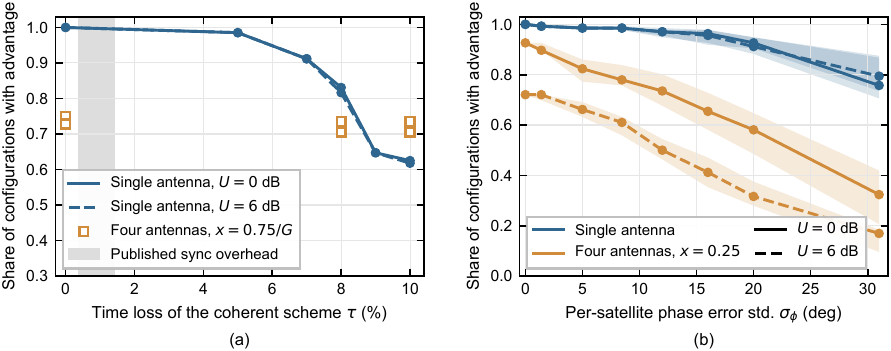}
\caption{Share of the 136 configurations that keep the advantage under synchronization costs. (a) Fraction $\tau$ of time that only the coherent architecture spends on synchronization, at fixed data-period power; open squares: four antennas at $\rho=0.25$ ($x=0.75/G$); grey band: reference-signal overhead of 0.36--1.43\% reported in~\cite{zhu2026multisat}. (b) Independent per-satellite phase errors with standard deviation $\sigma_\phi$, applied to the same policies; $8.46^\circ$ is the value measured at 5.4~GHz and $31^\circ$ its 20~GHz equivalent; lines: first of eight random phase draws, shading: range over all eight. Solid lines: $U=0$~dB; dashed lines: $U=6$~dB; the vertical axis of (a) starts at 0.3.}
\label{fig:sync}
\end{figure*}

Coherent transmission spends extra time on synchronization, so we charge the coherent architecture a time fraction $\tau$ that the reference architectures keep for data; its rate becomes $(1-\tau)R_{\mathrm C}$. With a single-antenna eavesdropper, the advantage holds in 134 of 136 configurations at $\tau=5\%$ and in 113 and 111 of 136 at $\tau=8\%$ for $U=0$ and 6~dB (Fig.~\ref{fig:sync}(a)). This tolerance is several times the published reference-signal overhead of 0.36--1.43\%~\cite{zhu2026multisat}. The count drops steeply between 8\% and 9\%, from 113 to 88 at $U=0$~dB. Each percent of time loss removes about 1\% of the coherent rate, about 0.04~bit/s/Hz here, from the advantage. At $\tau=0$ the advantage of many two- and three-satellite configurations lies close to 0.5~bit/s/Hz, and configurations of one geometry at different carriers and bandwidths have nearly equal advantages; these configurations cross the 0.15~bit/s/Hz threshold between 8\% and 9\%. With four antennas at $\rho=0.25$, the count changes little with $\tau$ (open squares in Fig.~\ref{fig:sync}(a)).

Residual carrier-phase error disturbs both the coherent focus and the AN null, so we apply independent per-satellite phase errors to the fixed policies. We use $\sigma=1.4^\circ$ and $8.46^\circ$, the largest short-baseline value and the flight-condition value measured for GNSS-based phase synchronization of bistatic and multistatic SAR satellites, referred to 5.4~GHz~\cite{rodriguessilva2025gnssphase}, together with $5^\circ$ and with $12^\circ$ to $31^\circ$, where $31^\circ$ is the same timing error referred to 20~GHz; we apply these angles as carrier-phase errors at both carriers. With a single-antenna eavesdropper, the advantage holds in 134 of 136 configurations up to $8.46^\circ$, and the eight phase draws change the count by at most two (Fig.~\ref{fig:sync}(b)). A four-antenna eavesdropper at $x=0.25$ is more sensitive: at $8.46^\circ$ the count falls by about 15\% from its value without phase error. At $31^\circ$, the advantage holds in 103 and 108 of 136 configurations for a single-antenna eavesdropper and in 44 and 23 for the four-antenna eavesdropper, at $U=0$ and 6~dB.

AN leakage into the user explains almost all of the user-side loss. At $5^\circ$, it accounts for about 97\% of the user's rate loss at both values of $U$, and for about 92\% at $31^\circ$, and the loss of coherent signal power is small in comparison. The measured null leakage grows as $\sigma^2$ across $1.4^\circ$, $5^\circ$ and $8.46^\circ$, as \eqref{eq:phase-iid} predicts.

\section{Discussion and Limitations}
\label{sec:discussion}
\subsection{Design Implications}
The results give a cluster designer three levers. The first is the number of coherent satellites. Every added satellite adds one between-satellite AN direction, and Proposition~\ref{prop:small} shows that the leakage through a sub-resolution aperture falls as $x^{2(G-1)}$; larger clusters therefore tolerate larger eavesdropper apertures. The second is the cluster size and carrier, which set $\Lambda_{\mathrm{adj}}$ (Table~\ref{tab:scale}). The third is synchronization. The time budget of 8\% is several times larger than the reference-signal overhead reported for joint phase synchronization~\cite{zhu2026multisat}, and the residual phase error mainly leaks AN into the user, which a designer can bound with \eqref{eq:phase-iid} before choosing the AN power.

Transmit power is a separate resource from secrecy. Under the common PFD limit, the coherent scheme uses about half the total power of the independent-stream scheme while reaching a higher regional rate (Fig.~\ref{fig:gain}(a)). A full energy comparison also needs the power for synchronization, shared random streams and processing, which depends on the platform~\cite{fotock2026secrecyenergy}.

\subsection{Limitations}
The study uses synthetic channels for 24 cluster geometries, so the 144 configurations share geometries and are related samples. The rates are Gaussian information rates for a quasi-static line-of-sight channel with known effective channels at the eavesdropper; Ka-band downlinks also see ionospheric fading, which calls for link adaptation~\cite{wang2026riskaware}. The PFD limit is one normalized spectral density bound in a 20~MHz reference bandwidth, applied to the aggregate cluster field at all elevations. Article~21 limits apply per space station, in reference bandwidths of 4~kHz or 1~MHz, and as a function of the angle of arrival~\cite{itu2024rr}; with these values the admissible data power depends on elevation and on how the cluster shares the limit among its satellites. The eavesdropper is a single passive uniform linear array with $m\le16$ and $U\le18$~dB, applied through the equally spaced projection of Lemma~\ref{lem:ula} on top of the per-satellite responses of each geometry; the threshold study of Fig.~\ref{fig:regimes} covers three and four satellites. Colluding or distributed eavesdroppers, two-dimensional arrays and eavesdroppers with $U$ above 18~dB see the cluster from more independent directions or at higher SNR, and the aperture limit of Design Rule~\ref{rule:two-regime}(ii) is expected to shrink for them. The phase-error anchor of $8.46^\circ$ was measured at 5.4~GHz; the same timing error gives about $31^\circ$ at 20~GHz, where a four-antenna eavesdropper removes the advantage in most configurations (Section~\ref{sec:sync}). The evaluation region excludes the focal disc and ends at $0.5h$, so grating lobes of the cluster pattern farther from the user lie outside it. Natural next steps are finite blocklength, these stronger eavesdropper classes and measured inter-satellite phase traces.

\section{Conclusion}
\label{sec:conclusion}
Coherent transmission with artificial noise lets a compact LEO cluster protect a ground region better than a single satellite or independent streams under the same PFD limit, power budget and AN capability. The AN occupies the $G-1$ between-satellite directions orthogonal to the user, and the rank-one common stream reaches the user with less data power than independent streams. Removing the gain requires an eavesdropper with at least $G$ antennas and an aperture of 0.1 to 1 times the adjacent-satellite fringe spacing $\lambda R/b_{\mathrm{adj}}$, the smaller fractions applying to higher eavesdropper SNR; below a tenth of that spacing the advantage holds in most configurations. The gain survives realistic synchronization overheads and phase errors of several degrees. These results turn the number of satellites, the cluster size and the carrier frequency into explicit design parameters for regional confidentiality.

\bibliographystyle{IEEEtran}
\bibliography{references}

\end{document}